\documentclass[11pt, a4paper]{article}

\usepackage{amsmath}
\usepackage{amssymb}
\usepackage{amsthm}
\usepackage{graphicx}
\usepackage{natbib}
\usepackage{xcolor}
\usepackage[colorlinks, citecolor=blue, urlcolor=blue]{hyperref}
\usepackage[left = 2.5cm, right = 2.5cm, bottom = 2.5cm, top = 2.5cm]{geometry}
\usepackage{authblk}
\usepackage{tabularray}
\usepackage{tblr-extras}
\UseTblrLibrary{booktabs}
\UseTblrLibrary{siunitx}
\UseTblrLibrary{caption}
\usepackage{xr}
\usepackage{bm}
\usepackage{pdfpages}
\usepackage{enumitem}

\newcommand*{\bb}{\boldsymbol}

\newtheoremstyle{example}
{1em} 
{1em} 
{} 
{} 
{\bfseries} 
{:} 
{.5em} 
{\thmname{#1} \thmnumber{#2}\thmnote{ (#3)}}
\theoremstyle{example}
\newtheorem{example}{Example}

\newtheoremstyle{theorem}
{1em} 
{1em} 
{\itshape} 
{} 
{\bfseries} 
{:} 
{.5em} 
{\thmname{#1} \thmnumber{#2}\thmnote{ (#3)}}

\theoremstyle{theorem}
\newtheorem{theorem}{Theorem}

\newtheorem{corollary}{Corollary}[theorem]

\theoremstyle{definition}

\newtheorem{assumption}{Assumption}

\author[1]{Ioannis Kosmidis\thanks{ioannis.kosmidis@warwick.ac.uk}}

\affil[1]{Department of Statistics, University of Warwick, CV4 7AL, Coventry, UK}

\title{Classifying maximum likelihood estimates of linear combinations
  in binomial and Poisson regression}

\def\bX{\bb{X}}
\def\bA{\bb{A}}
\def\bx{\bb{x}}
\def\by{\bb{y}}
\def\bpi{\bb{\pi}}
\def\bbi{\bb{b}}

\def\bd{\bb{d}}
\def\bbeta{\bb{\beta}}
\def\ba{\bb{a}}
\def\bw{\bb{w}}
\def\bzero{\bb{0}}
\def\bone{\bb{1}}

\begin{document}
\maketitle

\begin{abstract}
  Two linear programs completely classify the maximum likelihood
  estimate of any linear combination of parameters in
  binomial-response generalized linear models as being finite,
  diverging to positive or negative infinity along every
  likelihood-maximizing sequence, or being indeterminate. For an
  indeterminate combination, the profile likelihood equals the
  likelihood supremum at every finite value. The classification
  requires only a full-rank model matrix and a continuous, strictly
  increasing inverse link function with limits zero and one at
  negative and positive infinity, respectively. The latter conditions
  hold for popular links, including logit, probit, log-log,
  complementary log-log, and cauchit. Strict log-concavity of the
  inverse link and its complement ensures uniqueness of finite
  estimates. Our results cover regression parameters by choosing
  standard basis vectors for the linear combination. The data are
  separated if and only if at least one individual parameter estimate
  is not classified as finite. We also show how our results and
  procedures extend to Poisson and multinomial regression models, and
  models that admit relevant likelihood representations.
\end{abstract}

\section{Introduction}
\label{sec:intro}

Separation in binomial-response generalized linear models results in
the likelihood having a finite supremum that is not attained at any
vector of finite regression parameters, which can impact both
estimation and inference, and can go unnoticed with standard maximum
likelihood estimation routines. Conditions for the existence of finite
maximum likelihood estimates have a long history, including the
binomial-response results of \citet{silvapulle:1981} and the geometric
treatment of complete and quasi-complete separation by
\citet{albert+anderson:1984}. In practice, linear programs can be used
to detect separation without estimating the model \citep[see, for
example,][]{albert+anderson:1984, silvapulle+burridge:1986,
  konis:2007}.

In applications, however, interest often concerns linear combinations
of regression parameters, and detecting separation does not
automatically determine what the likelihood implies about them. For
example, the consequences of separation for the maximum likelihood
estimates of a contrast cannot generally be inferred from the
behaviour of the estimates defining it. Two parameter estimates may
both diverge to positive infinity while their difference converges to
a finite value. As a result, such combinations can remain useful even
when the individual regression parameters have no finite maximum
likelihood estimates \citep[see, for
example,][p.~154-155]{rindskopf:2002}. Other contrasts may diverge to
plus or minus infinity, or take arbitrary values along sequences
approaching the likelihood supremum.

\begin{example}[Endometrial histology grade]
  \label{ex:endo}
  As an illustration, we consider the endometrial data set in
  \citet{heinze+schemper:2002}. The data set consists of 79 primarily
  diagnosed cases of endometrial cancer, and for each case it records
  the histology grade (HG; 0 for low grade, and 1 for high grade), and
  risk factors including the neovascularization (NV; coded here as 1
  for absent, and 0 for present), the pulsatility index of arteria
  uterina (PI), and the endometrium height (EH). Figure~\ref{fig:endo}
  shows the profile log-likelihood for four regression parameters of a
  complementary log-log regression of the probability of high HG on
  NV, PI, EH and the interaction of NV and PI, including an
  intercept. The implied model matrix has full rank. The maximum
  likelihood estimate of the coefficient of NV diverges to minus
  infinity, that of EH is finite ($-2.569$), while those of PI and its
  interaction with NV are indeterminate, in the sense that any
  prescribed sequence of real values can be realized along a
  likelihood maximizing sequence. What is perhaps initially
  counter-intuitive in this example is that, although the maximum
  likelihood estimates of PI and its interaction with NV are
  indeterminate, the effect of PI among patients without
  neovascularization, adjusted for EH, is finite ($-0.047$).

\begin{figure}[t]
  \centering
  \includegraphics[width = \linewidth]{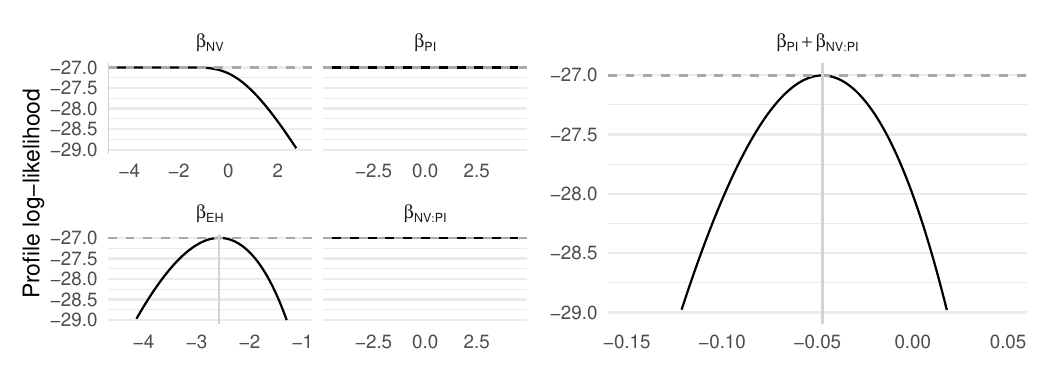}
  \caption{Left: Profile log-likelihood for four coefficients of the
    complementary log-log regression of the probability of histology
    grade being high on the neovascularization ($\beta_{\rm NV}$), the
    pulsatility index of arteria uterina ($\beta_{\rm PI}$), the
    endometrium height ($\beta_{\rm EH}$) and the interaction of the
    neovascularization and the pulsatility index ($\beta_{\rm NV:PI}$)
    from the endometrial dataset described in
    Section~\ref{sec:intro}. Right: Profile log-likelihood of the same
    model for the pulsatility index effect among patients without
    neovascularization, adjusted for endometrium height
    ($\beta_{\rm PI} + \beta_{\rm NV:PI}$). The horizontal dashed
    lines are at the log-likelihood supremum, and the vertical lines
    indicate the finite maximum likelihood estimates for
    $\beta_{\rm EH}$
    and
    $\beta_{\rm PI} + \beta_{\rm NV:PI}$.
  }
  \label{fig:endo}
\end{figure}
\end{example}

Several works have studied parameter combinations under separation,
when a finite maximum likelihood estimate is not available.
\citet{clarkson+jennrich:1991} develop an extended maximum likelihood
procedure that combines linear programming to identify diverging
predictor components with optimization of a finite residual
likelihood, without requiring concavity of the log-likelihood.
\citet{verbeek:1992} constructs compactifications of generalized
linear models and explains why boundary fits need not determine unique
representations of the regression parameters. \citet{kolassa:1997}
explicitly recovers a finite parameter subspace in logistic regression
and uses it for approximate conditional inference. For exponential
families, directions of recession and limiting families set the
geometric foundations of parameter information retained at the
boundary
\citep{geyer:2009,rinaldo+fienberg+zhou:2009}. \citet{fienberg+rinaldo:2012}
characterize estimable linear combinations of natural parameters in
extended log-linear models. For generalized linear models,
\citet{correia+guimaraes+zylkin:2026} establish conditions for
estimation and inference about finite parameters and linear
combinations of parameters under separation, and
\citet[][Supplementary Appendix, Section 7]{dhaene+jochmans:2015}
discuss infinite estimates and constant profile likelihoods in
specific binary-response models.

In this work, we provide necessary and sufficient conditions for the
complete classification of the maximum likelihood estimate of any
linear combination of regression parameters in binomial-response
generalized linear models, according to the behaviour of likelihood
maximizing sequences. The classification includes: finite, diverging
to positive infinity, diverging to negative infinity, or
indeterminate. The classification requires only a full-rank model
matrix, and a continuous, strictly increasing inverse link with limits
zero and one at negative and positive infinity,
respectively. Therefore, it applies widely to applications with
commonly-used link functions such as logit, probit, log-log,
complementary log-log and cauchit. The classification is determined
only by the observed responses, the model matrix and the specified
linear combination of parameters. Along every likelihood-maximizing
sequence, a finite estimate remains bounded, and a diverging one tends
to the corresponding infinity. Strict log-concavity of the inverse
link and its complement ensures that each combination classified as
finite converges to a common finite value. In the indeterminate case,
any prescribed sequence of real values can be realized along a
maximizing sequence. Consequently, as in Figure~\ref{fig:endo}, the
profile log-likelihood supremum equals the log-likelihood supremum at
every real value of the linear combination.

The necessary and sufficient conditions concern the optimum of two
linear programs that can be solved independently. The programs provide
a direct and easy-to-implement route to classify the maximum
likelihood estimate of any linear combination of parameters, avoiding
attempts to combine parameter-wise classifications. Importantly,
choosing standard basis vectors for the linear combination returns the
classifications of any individual regression parameter, which can also
be used to detect separation; the data are separated if and only if at
least one individual parameter estimate is classified as not
finite. We also show how the same results and procedures transfer to
Poisson and multinomial regression models, and a wide range of models
that admit relevant likelihood representations.

The four cases, conclusions for every maximizing sequence, weak
inverse-link assumptions, and the implementation through two linear
programs add the classification of the maximum likelihood estimates of
linear combinations of parameters to statistical practice, and can be
readily implemented in established separation detection
workflows. This has been done in the detectseparation R package
\citep{detectseparation} since version 0.5.


\section{Binomial-response generalized linear models}

\subsection{Model}
\label{sec:model}

Suppose that we observe realizations $(s_1, f_1), \ldots, (s_n, f_n)$
of independent pairs of non-negative counts of successes and failures
with $m_i = s_i + f_i > 0$ fixed, and corresponding $p$-vectors of
covariates $\bx_1, \ldots, \bx_n$. In a binomial-response generalized
linear model \citep[see, for
example,][Chapter~4]{mccullagh+nelder:1989} with inverse link function
$G: \Re \to (0, 1)$, the probability of success is set to
$\pi_i = G(\eta_i)$ with $\eta_i = \bx_i^\top \bbeta + o_i$, where
$o_i$ denotes a potential fixed, finite offset. Omitting any terms
that do not depend on $\bbeta$, the log-likelihood is
$\ell(\bbeta) = \sum_{i = 1}^n [ s_i \log G(\eta_i) + f_i \log \{1 -
G(\eta_i)\} ]$. Let $\bX$ be the model matrix with $i$th row
$\bx_i^\top$. We make the following two assumptions.
\begin{assumption}\label{ass:full-rank}
  The model matrix $\bX$ has full rank $p$.
\end{assumption}
\begin{assumption}\label{ass:inv-link}
  The inverse link function $G(\cdot)$ is a continuous and strictly
  increasing function with limits zero and one at $-\infty$ and
  $+\infty$, respectively.
\end{assumption}  

Both assumptions are satisfied in a wide range of applications of
binomial-response generalized linear models, with commonly used link
functions, such as logit, probit, log-log, complementary log-log and
cauchit.

\subsection{Separation cone}

Let $\bX_t$ have rows $\bx_r^\top$ with $r \in I_t$, with
$t \in \{0, 1\}$, where $I_1 = \left\{i : s_i > 0 \right\}$ and
$I_0 = \left\{i: f_i > 0 \right\}$. An observation with $s_i > 0$ and
$f_i > 0$ contributes rows to both $\bX_0$ and $\bX_1$. Also, let
$\zeta_r = [\bA \bbeta]_r$, and
$\bw = (\tilde{s}^\top, \tilde{f}^\top)^\top$, where $\tilde{s}$ and
$\tilde{f}$ are the vectors of positive success and failure counts,
corresponding to the rows of the matrix
$\bA = [\bX_1^\top, -\bX_0^\top]^\top$. Then, the log-likelihood is
\begin{equation}
  \label{eq:loglik}
\ell(\bbeta) = \sum_{r = 1}^{k} w_r \log q_r(\zeta_r) \, ,
\end{equation}
with $k = |I_0| + |I_1|$, and $q_r(u) = G(u + \tilde{o}_r)$ if $w_r$
corresponds to a success, and $q_r(u) = 1 - G(-u + \tilde{o}_r)$, if
$w_r$ corresponds to a failure, where $\tilde{o}_r$ is the offset
corresponding to the success or failure $w_r$.  Under
Assumption~\ref{ass:inv-link}, the log-likelihood contribution
$w_r \log q_r(u)$ is continuous and strictly increasing in $u$,
tending to $-\infty$ as $u \to -\infty$ and to zero as
$u \to +\infty$. Hence,
$\ell^*=\sup_{\bbeta\in \Re^p}\ell(\bbeta) \le 0$. A sequence
$\{\bbeta^{(m)}\}$ is called likelihood-maximizing if
$\ell(\bbeta^{(m)}) \to \ell^*$ as $m \to \infty$.

The separation cone of the binomial-response generalized linear model
in Section~\ref{sec:model} is
$C = \left\{ \bbi \in \Re^p: \bA \bbi \ge \bzero_k \right\}$, where
$\bzero_k$ is a vector of $k$ zeros, and inequalities are understood
component-wise when they apply to vectors. The nonzero elements of $C$
are called separating directions, and for $\bd \in C$, the components
of $\bA\bd$ are the signed margins. The inequalities that define $C$
here are the classical separation conditions for logistic regression
in \citet{albert+anderson:1984}.

Every row of $\bX$ appears in $\bA$ up to a sign, so, from
Assumption~\ref{ass:full-rank}, $\bA$ also has rank $p$.  The
log-likelihood is nondecreasing along directions in $C$ and strictly
increasing along every nonzero direction in $C$; see
Lemma~\ref{lemma:supp:cone-monotonicity} in the Supplementary Material
document. The monotonicity of the likelihood has a direct
interpretation in terms of success and failure probabilities.  For
$\bd\in C$ along $\bbeta+t\bd$, $t\ge0$, $i\in I_1\setminus I_0$
implies that $\bx_i^\top\bd\ge0$, so the success probability is
nondecreasing; $i\in I_0\setminus I_1$ implies that
$\bx_i^\top\bd\le0$, so the failure probability is nondecreasing; and
$i\in I_0\cap I_1$ implies that $\bx_i^\top\bd=0$, so both the success
and failure probabilities remain constant.

The separation cone $C$ gives rise to three mutually exclusive and
exhaustive cases: a) complete separation occurs when $C \ne \{0\}$
with some direction satisfying $[\bA \bd]_r > 0$ for every
$r \in \{1, \ldots, k\}$; b) quasi-complete separation occurs when
$C \ne \{0\}$ but no direction satisfies $[\bA \bd]_r > 0$ for every
$r \in \{1, \ldots, k\}$; c) overlap occurs when $C = \{0\}$, or
equivalently, every non-zero direction has at least one negative
signed margin. \citet{albert+anderson:1984} give corresponding
geometric characterizations for baseline-category logit models, and
prove that separation excludes a finite maximum likelihood estimate of
the parameter vector, whereas overlap implies that a finite maximum
likelihood estimate exists. This geometric classification is relevant
to likelihood maximization because $C$ contains exactly the directions
along which the likelihood is nondecreasing from every finite
parameter vector.

Early results on the existence and uniqueness of maximum likelihood
estimates in binomial-response and other generalized linear models can
be found in \citet{wedderburn:1976} and \citet{silvapulle:1981}, which
have since been developed further in the literature. For completeness
and without claiming any novelty for those results,
Section~\ref{sec:supp:separation-finiteness} of the Supplementary
Material document provides self-contained statements and proofs
relating separation and overlap to the existence of finite maximum
likelihood estimates under Assumption~\ref{ass:full-rank} and
Assumption~\ref{ass:inv-link} in the current setting, and establishing
uniqueness under overlap, through additional strict concavity conditions.


\section{Limits of linear combinations of regression parameters}
\label{sec:limits-lcs}

Consider a linear combination of interest $\theta = \ba^\top\bbeta$, for a vector
$\ba \in \Re^p$, and the linear programs
\begin{equation}
  \label{eq:lps}
  L_{\ba} = \min_{\bd \in C \cap [-1,1]^p}\ba^\top \bd \, ,
  \qquad
  U_{\ba} = \max_{\bd \in C \cap [-1,1]^p}\ba^\top \bd \,.
\end{equation}
Note that $\bd = \bzero_p$ is feasible so $L_{\ba} \le 0 \le
U_{\ba}$. The main result of this work is that, under only
Assumption~\ref{ass:full-rank} and Assumption~\ref{ass:inv-link}, the
signs of $L_{\ba}$ and $U_{\ba}$ give necessary and sufficient
conditions for classifying the maximum likelihood estimate of $\theta$
as finite, diverging to positive or negative infinity along every
likelihood-maximizing sequence, or indeterminate.

\begin{theorem}[Classification of the maximum likelihood estimate of $\theta$]
  \label{thm:lps}
  For a binomial-response generalized linear model satisfying
  Assumption~\ref{ass:full-rank} and Assumption~\ref{ass:inv-link},
  the maximum likelihood estimate of $\theta$ is
  \begin{enumerate}[label=(\alph*), ref=(\alph*)]
  \item \label{ca:finite} finite, if and only if $L_{\ba} = 0 = U_{\ba}$;
  \item \label{ca:minus-inf} diverging to $-\infty$, if and only if $L_{\ba} < 0 = U_{\ba}$;
  \item \label{ca:plus-inf} diverging to $+\infty$, if and only if $L_{\ba} = 0 < U_{\ba}$;
  \item \label{ca:indet}  indeterminate, if and only if $L_{\ba} < 0 < U_{\ba}$,
  \end{enumerate}
  in~(\ref{eq:lps}). Cases~\ref{ca:finite}, \ref{ca:minus-inf}, and
  \ref{ca:plus-inf} apply along every likelihood maximizing
  sequence. Case~\ref{ca:indet} means that any prescribed sequence of
  real values of $\theta$ can be realized along a
  likelihood-maximizing sequence.
\end{theorem}

Case~\ref{ca:finite}, in particular, is understood as bounded along
every likelihood-maximizing sequence. For example, for a cauchit link
with $G(t) = 1/2 + \arctan{t}/\pi$, a binomial-regression model with
two successes at $x_1 = -1/2$ and $x_2 = 1/2$, no intercept, and two
offsets equal to $-1/2$ gives a likelihood
$G(\beta/2 - 1/2)G(-\beta/2 - 1/2)$, which is maximized at
$\hat\beta \in \{-1, 1\}$. In that case,
$C= \{d:-d/2\ge0,\ d/2\ge0\}=\{0\}$, and $L_{1} = U_{1} = 0$.

The following corollary classifies the behaviour of the
profile log-likelihood about $\theta$.

\begin{corollary}[Profile log-likelihood behaviour]
  \label{cor:profile-behaviour}
  In addition to the assumptions of Theorem~\ref{thm:lps}, suppose that
  $\ba \ne \bzero_p$, and define the profile log-likelihood
  $\ell_{(\theta)}(t) = \sup_{\bbeta: \ba^\top\bbeta = t}\ell(\bbeta)$,
  $t\in\Re$. Then, the four cases in Theorem~\ref{thm:lps} imply, respectively:
  \begin{enumerate}[label=(\alph*), ref=(\alph*)]
  \item \label{cap:finite} $\ell_{(\theta)}(t)\to-\infty$ as $|t|\to\infty$.
  \item \label{cap:minus-inf} $\ell_{(\theta)}$ is strictly
    decreasing, with $\ell_{(\theta)}(t) \to \ell^*$ as $t \to -\infty$, and $\ell_{(\theta)}(t) \to -\infty$ as $t \to +\infty$.
    
  \item \label{cap:plus-inf} $\ell_{(\theta)}$ is strictly
    increasing, with $\ell_{(\theta)}(t) \to -\infty$ as $t \to -\infty$, and $\ell_{(\theta)}(t) \to \ell^*$ as $t \to +\infty$.
  \item \label{cap:indet} $\ell_{(\theta)}(t) = \ell^*$ for every $t\in\Re$.
  \end{enumerate}
  For cases~\ref{cap:minus-inf} and~\ref{cap:plus-inf}, $\ell_{(\theta)}(t) < \ell^*$ at every  finite $t$.
\end{corollary}

The following corollary strengthens the finite classification in
Theorem~\ref{thm:lps} to convergence to a common finite value, under
additional strict log-concavity conditions.

\begin{corollary}[Uniqueness of finite limits]
  \label{cor:finite-uniqueness}
  In addition to the assumptions of Theorem~\ref{thm:lps}, suppose that
  both $\log G(u)$ and $\log(1-G(u))$ are strictly concave. If
  $L_{\ba} = 0 = U_{\ba}$, then there is a finite value $\theta^*$
  such that $\ba^\top\bbeta^{(m)}\longrightarrow \theta^*$ along every
  likelihood-maximizing sequence $\{\bbeta^{(m)}\}$.
\end{corollary}

We should note that Theorem~\ref{thm:lps},
Corollary~\ref{cor:profile-behaviour}, and
Corollary~\ref{cor:finite-uniqueness} apply under both separation and
overlap. The proofs of Theorem~\ref{thm:lps},
Corollary~\ref{cor:profile-behaviour}, and
Corollary~\ref{cor:finite-uniqueness} are in
Section~\ref{sec:supp:limits},
Section~\ref{sec:supp:profile-behaviour}, and
Section~\ref{sec:supp:finite-uniqueness} of the Supplementary Material
document, respectively.

\section{Limits of regression parameters}
\label{sec:limits-coef}

We can use Theorem~\ref{thm:lps} to also classify the maximum
likelihood estimate of $\beta_j$ by setting $\ba$ to the $j$th
standard basis vector and solving the linear programs
in~(\ref{eq:lps}) $(j = 1,\ldots, p)$. Clearly, this provides a
procedure to detect separation and determine its consequences; after
solving the two linear programs in~(\ref{eq:lps}) for each
$j \in \{1, \ldots, p\}$, the data are separated if and only if at
least one maximum likelihood estimate is not classified as finite;
see Theorem~\ref{thm:supp:existence} in the Supplementary Material
Document on the existence of a finite maximizer if and only if there
is overlap.

If the aim is just separation detection, then it is sufficient to 
solve the linear program
\begin{equation}
  \label{eq:lp-konis}
  M = \max_{\bd \in C \cap [-1,1]^p} \bone_k^\top \bA \bd 
\end{equation}
of \citet{konis:2007}; separation occurs if $M > 0$, and overlap
occurs if $M = 0$. Although the value of $M$ determines whether
separation occurs, the solution $\bd^*$ does not generally determine
the classifications of individual coefficient estimates. To see that,
consider $\eta_i = \beta_1 + \beta_2 x_i$, with
$x_1 = -2, x_2 = 1, x_3 = 2$, and
$(s_1, f_1) = (0, 1), (s_2, f_2) = (s_3, f_3) = (1, 0)$. Then,
$$
\bA = \begin{bmatrix}
  1 & 1 \\
  1 & 2 \\
  -1 & 2 
\end{bmatrix} \, ,
$$
and $M = 6$ at $\bd^*= (1, 1)^\top$. On the other hand~(\ref{eq:lps})
and Theorem~\ref{thm:lps} give that the maximum likelihood estimate of
$\beta_1$ is indeterminate
($-1 = L_{(1, 0)^\top} < 0 < U_{(1, 0)^\top} = 1$) and the maximum
likelihood estimate of $\beta_2$ diverges to $+\infty$
($L_{(0, 1)^\top} = 0 < U_{(0, 1)^\top} = 1$).

We can distinguish between complete and quasi-complete separation by
maximizing the minimum signed margin via the linear program
\begin{equation}
  \label{eq:lp-max-min}
  T = \max_{\bd \in [-1,1]^p} \min_{r \in \{1, \ldots, k\}} [\bA \bd]_r \,,
\end{equation}
which is a special case of the maximum margin problem in
\citet[Section 2.2]{freund+grigas+mazumder:2018}.  Then, complete
separation occurs if and only if $T > 0$, and overlap or
quasi-complete separation occurs if and only if $T = 0$. To see that,
if $T > 0$ then all signed margins at the optimal direction $\bd^*$
are positive, and the resulting hyperplane $\bx^\top \bd^* = 0$ has all
success rows of $\bX$ on its positive side and the failure rows on its
negative side, and none on it. Conversely, a strictly separating
direction can be scaled into $[-1, 1]^p$ while keeping every margin
positive. Also, if $T = 0$, then $\bd^* = \bzero_p$ is an optimal
direction. Under overlap, $\bd^* = \bzero_p$ is the only optimal
direction, whereas under quasi-complete separation non-zero optimal
directions also exist. Hence, $T > 0$ identifies complete separation,
while $M > 0$ together with $T = 0$ identifies quasi-complete
separation.

In exact arithmetic, the signs of $L_{\ba}$ and $U_{\ba}$ do not
depend on the size of the box. Furthermore, the classification is
preserved if the columns of $\bX$ are rescaled, provided that $\ba$ is
transformed to represent the same linear combination. Floating-point
solutions, however, can be sensitive to scaling. For $\ba\ne\bzero_p$,
we suggest rescaling the columns of $\bX$ to unit norm and normalizing
the transformed objective vector before solving~(\ref{eq:lps}). An
optimum from a floating-point solution is treated as nonzero when its
absolute value exceeds a specified tolerance.

\begin{example}[Endometrial histology grade; continued]
  \begin{table}[t!]
\centering
\begin{talltblr}[         
caption={Numerical estimates and estimated standard errors (in parentheses), as reported by the \texttt{glm()} R function, the classification of the estimates according to Theorem~\ref{thm:lps}, and the actual maximum likelihood estimates (ML estimate) of the parameters of the model in Example~\ref{ex:endo}. In the final column, blank point estimates indicate indeterminacy, and standard errors are reported only for finite estimates.},
label={tab:endo},
]                     
{                     
colspec={Q[]Q[]Q[]Q[]},
hline{2}={1-4}{solid, black, 0.05em},
hline{4}={1-4}{solid, black, 0.05em},
hline{6}={1-4}{solid, black, 0.05em},
hline{8}={1-4}{solid, black, 0.05em},
hline{10}={1-4}{solid, black, 0.05em},
hline{1}={1-4}{solid, black, 0.08em},
hline{12}={1-4}{solid, black, 0.08em},
column{2}={si={table-format=-4.2,table-align-text-after=false,input-symbols={-,\*+()}},},
cell{1}{2}={guard,halign=c,},
column{4}={si={table-format=-1.2,table-align-text-after=false,input-symbols={-,\*+()}},},
cell{1}{4}={guard,halign=c,},
cell{1,3,5,7,9,11}{1}={}{halign=l},
cell{1,3,5,7,9,11}{3}={}{halign=l},
cell{2,4,6,8,10}{1}={r=2}{halign=l, valign=h},
cell{2,4,6,8,10}{3}={r=2}{halign=l, valign=h},
cells={font=\small},
}                     
Parameter & glm() & Classification & ML estimate \\
$\beta_{\rm NV}$ & -3.28 & negative infinity & {$\to -\infty$} \\
$\beta_{\rm NV}$ & (2447.14) & negative infinity &  \\
$\beta_{\rm PI}$ & -0.02 & indeterminate &  \\
$\beta_{\rm PI}$ & (110.67) & indeterminate &  \\
$\beta_{\rm EH}$ & -2.57 & finite & -2.57 \\
$\beta_{\rm EH}$ & (0.68) & finite & (0.68) \\
$\beta_{\rm NV:PI}$ & -0.03 & indeterminate &  \\
$\beta_{\rm NV:PI}$ & (110.67) & indeterminate &  \\
$\beta_{\rm PI} + \beta_{\rm NV:PI}$ & -0.05 & finite & -0.05 \\
$\beta_{\rm PI} + \beta_{\rm NV:PI}$ & (0.03) & finite & (0.03) \\
\end{talltblr}
\end{table}
 As a demonstration of Theorem~\ref{thm:lps},
  we return to Example~\ref{ex:endo} on the association of endometrial
  histology grade with risk factors. The linear
  programs~(\ref{eq:lps}) have been implemented in the
  detectseparation R package
  \citep{detectseparation}. Table~\ref{tab:endo} shows the numerical
  estimates and estimated standard errors returned by the
  \texttt{glm()} R function for the parameters of the model in
  Example~\ref{ex:endo}, along with their classifications according to
  Theorem~\ref{thm:lps}, and the actual maximum likelihood
  estimates. The latter figures confirm the findings from
  Figure~\ref{fig:endo}. The maximum likelihood estimate for
  $\beta_{\rm NV}$ diverges to negative infinity, those for
  $\beta_{\rm PI}$ and $\beta_{\rm NV:PI}$ are indeterminate, and
  those for $\beta_{\rm EH}$ and $\beta_{\rm PI} + \beta_{\rm NV:PI}$
  are finite. For the finite estimates of $\beta_{\rm EH}$ and
  $\beta_{\rm PI} + \beta_{\rm NV:PI}$, the estimated standard errors
  are approximately $0.68$ and $0.03$,
  respectively. Corollary~\ref{cor:profile-behaviour} explains the
  behaviour of the profile log-likelihoods in Figure~\ref{fig:endo},
  and Corollary~\ref{cor:finite-uniqueness} ensures the uniqueness of
  the finite estimates.

\end{example}

\section{Special cases and binomial likelihood representations}

A prominent special case of the binomial regression model in
Section~\ref{sec:model} is the Bradley-Terry model for paired
comparisons \citep{hamilton+tawn+firth:2026}, which links the logit of
the probability that one item beats another to the difference of the
item strengths on the link scale. Replacing the logit link with a
probit link gives the Thurstone-Mosteller model. Another prominent
case is the one-parameter item-response model, which links the
probability that a subject answers an item correctly to the subject's
ability minus the item's difficulty \citep[see][for a
review]{chen+li+liu+ying:2025}. With logit and probit links, this is
the Rasch model and the one-parameter normal-ogive model,
respectively. Here, abilities and difficulties are treated as fixed
unknown parameters and are estimated jointly by maximum
likelihood. Adding a constant to all strengths, or to all abilities
and difficulties, leaves the model unchanged, so identifiability is
commonly ensured by fixing one strength or difficulty, or the sum of
the strengths or difficulties, to zero.

In addition, sequential models for ordinal responses with linear
predictors, including continuation ratio logit models, admit a
binomial likelihood representation \citep[see, for
example,][Section~2.2]{tutz:2022}. The multinomial log-likelihood
equals the sum of binomial log-likelihood contributions, one for each
stage an observation reaches. That binomial log-likelihood
representation preserves the original link function, parameter vector
and stage-specific linear predictors and adds no extra parameters. As
a result, likelihood-maximizing sequences and the behaviour of any
linear combination of the parameters along them are unchanged.  This
holds for both shared and category-specific coefficients.

After imposing the necessary identifiability constraints, and ensuring
that the resulting model matrices have full column rank (and that the
inverse link function of the sequential model satisfies
Assumption~\ref{ass:inv-link}), the results of
Section~\ref{sec:limits-lcs} can readily be used to classify the
maximum likelihood estimates of any linear combination of parameters
in all the above models.

Note that for the same data and identifiability constraints, the
classification of any linear combination of parameters is the same for
the Bradley-Terry model and the Thurstone-Mosteller model, and the
same holds for the Rasch and the one-parameter normal-ogive model.



\section{Poisson likelihood representations}

\subsection{Poisson regression with linear predictors}
\label{sec:poisson}

Suppose that the observations are realizations of independent Poisson
counts with means $\mu_i = h(\eta_i)$, where
$\eta_i = \bx_i^\top\bbeta + o_i$. Omitting terms that do not depend
on $\bbeta$, the log-likelihood is
\begin{equation}
  \label{eq:p-loglik}
  \ell_{\rm (P)}(\bbeta)=\sum_i\{y_i\log h(\eta_i)-h(\eta_i)\}\,.
\end{equation}
Let $\ell_{\rm (P)}^* = \sup_{\bbeta\in \Re^p}\ell_{\rm (P)}(\bbeta)$. We make the
following assumptions on the model matrix and the inverse link
function.
\begin{assumption}\label{ass:p-full-rank}
  The model matrix $\bX$ has full rank $p$.
\end{assumption}
\begin{assumption}\label{ass:p-inv-link}
  The inverse link function $h(\cdot)$ is a continuous and strictly
  increasing function with limits zero and $+\infty$ at $-\infty$ and
  $+\infty$, respectively.
\end{assumption}  
These assumptions correspond to those of Section~\ref{sec:model} for
the binomial regression model, and are satisfied in a wide range of
applications of Poisson regression, for example, using log-linear
models. Another supported inverse link is the soft-plus function
\citep{wiemann+etal:2024}, which closely approximates the identity
link for positive values of the linear predictor, without the need to
enforce constraints for respecting the range of the Poisson mean.

Let $\bX_+$ and $\bX_0$ contain the rows of $\bX$ corresponding to
positive and zero counts, respectively, and define
$\bA_{\rm (P)} = [\bX_+^\top, -\bX_+^\top, -\bX_0^\top]^\top$ and
the cone
$C_{\rm (P)} = \left\{ \bbi \in \Re^p: \bA_{\rm (P)} \bbi \ge \bzero \right\}$. These are the usual Poisson separation
conditions; see, for example,
\citet[][Proposition~1]{correia+guimaraes+zylkin:2026}.

The classification of the maximum likelihood estimate of
$\theta = \ba^\top \bbeta$ in Theorem~\ref{thm:lps} applies unaltered
with Assumption~\ref{ass:p-full-rank} and
Assumption~\ref{ass:p-inv-link} in place of
Assumption~\ref{ass:full-rank} and Assumption~\ref{ass:inv-link},
respectively, and $C_{\rm (P)}$ in place of $C$ in~(\ref{eq:lps}). The
proof is along the same steps as in Section~\ref{sec:supp:limits},
using Lemmas~\ref{lemma:supp:p-level-set-bounds},
\ref{lemma:supp:p-cone-monotonicity}, and
\ref{lemma:supp:p-margin-divergence} in place of
Lemmas~\ref{lemma:supp:level-set-bounds},
\ref{lemma:supp:cone-monotonicity}, and
\ref{lemma:supp:margin-divergence}, respectively.

In fact, a comparison of $C_{\rm (P)}$ with $C$ shows that an
implementation of the linear programs~(\ref{eq:lps}) for binomial
regression models can be reused for the classification in Poisson
regression, by preserving the model matrix and recoding every positive
count to an observation with one success and one failure, and every
zero count to an observation with no success and one failure.

The same behaviour of the profile log-likelihood described in
Corollary~\ref{cor:profile-behaviour} holds for Poisson regression
under Assumption~\ref{ass:p-full-rank} and
Assumption~\ref{ass:p-inv-link}. Uniqueness of finite estimates as in
Corollary~\ref{cor:finite-uniqueness} holds if each Poisson
log-likelihood contribution $y_i\log h(u) - h(u)$ is strictly concave,
as is the case for the log and soft-plus links. The proofs follow the
same arguments using the Poisson upper-level-set bounds, cone
monotonicity, and likelihood contributions.

\subsection{Baseline-category logit models}
\label{sec:multinomial}

Suppose that $\by_1, \ldots, \by_n$ are realizations of independent
multinomial count vectors with
$\by_i = (y_{i1}, \ldots, y_{iJ})^\top$, where the totals
$m_i = \sum_{j = 1}^J y_{ij}$ are known and positive, and the category
probabilities are $\bpi_i = (\pi_{i1}, \ldots, \pi_{iJ})^\top$ with
$\sum_{j = 1}^J \pi_{ij} = 1$. The baseline-category logit 
model links $\bpi_i$ with a $p$-vector of covariates $\bx_i$ through
\begin{equation}
  \label{eq:multinomial}
  \log\left(\frac{\pi_{ij}}{\pi_{iJ}}\right)
  = \bx_i^\top\bbeta_j,
  \quad (i = 1, \ldots, n; j = 1, \ldots, J - 1) \, .
\end{equation}
Write $\bbeta = (\bbeta_1^\top, \ldots, \bbeta_{J-1}^\top)^\top$.

Model~(\ref{eq:multinomial}) can be equivalently expressed as a
Poisson log-linear model. If $Y_{11}, \ldots, Y_{nJ}$ are
independently Poisson with means
\begin{equation}
  \label{eq:poisson-multinomial}
  \mu_{ij} = \exp(\phi_i + \bx_i^\top\bbeta_j)\,, \quad \mu_{iJ} = \exp(\phi_i)
  \quad (i = 1, \ldots, n; j = 1, \ldots, J - 1) \, ,
\end{equation}
then, conditioning on the multinomial totals gives the log-likelihood
of the multinomial model~(\ref{eq:multinomial}); see
\citet{birch:1963} and \citet{palmgren:1981}. The parameters
$\phi_1, \ldots, \phi_n$ are nuisance parameters specific to each
multinomial vector. In addition, maximizing the log-likelihood of
model~(\ref{eq:poisson-multinomial}) over the nuisance parameters
$\phi_1,\ldots,\phi_n$ automatically enforces
$\sum_{j=1}^J \mu_{ij} = m_i$.

As a result, every multinomial likelihood-maximizing sequence is also
a maximizing sequence for the Poisson profile likelihood after
profiling out the nuisance parameters. Conversely, the $\bbeta$
components of every Poisson likelihood-maximizing sequence for
model~\ref{eq:poisson-multinomial} form a multinomial
likelihood-maximizing sequence. If the covariate matrix with rows
$\bx_i^\top$ has full column rank, the model matrix of the Poisson
model~(\ref{eq:poisson-multinomial}) also has full column rank. Hence,
the Poisson classification in Section~\ref{sec:poisson} applies
directly to any specified linear combination
$\theta = \ba^\top\bbeta$. We can use the model matrix of
model~(\ref{eq:poisson-multinomial}) in the linear
programs~(\ref{eq:lps}), assigning zero objective coefficients to the
nuisance parameters.

\begin{example}[Alligator food choices]
  \label{ex:alli}

  \begin{table}[t!]
\centering
\begin{talltblr}[         
caption={Maximum likelihood estimates of the parameters of the baseline-category logit model in Example~\ref{ex:alli}. Blank entries indicate indeterminacy. The reference response category is Fish. Each row reports coefficient estimates for the log odds of the indicated category relative to Fish. 1 corresponds to intercepts; S encodes size (1 for greater than $2.3$ meters long, 0 otherwise); G encodes gender (1 for female, 0 for male); Ok, Tr, and Ge are dummy variables for lakes Oklawaha, Trafford, and George, respectively (using Hancock as the reference lake), and G:Ok, G:Tr, and G:Ge represent the corresponding interactions with G.},
label={tab:alli},
]                     
{                     
colspec={Q[]Q[]Q[]Q[]Q[]Q[]Q[]Q[]Q[]Q[]},
hline{2}={1-10}{solid, black, 0.05em},
hline{1}={1-10}{solid, black, 0.08em},
hline{6}={1-10}{solid, black, 0.08em},
column{1}={}{halign=l},
column{2-10}={}{halign=r},
cells={font=\small},
}                     
& 1 & S & G & Ok & Tr & Ge & G:Ok & G:Tr & G:Ge \\
Invertebrate & $-2.09$ & $-1.52$ & $0.44$ & $2.80$ & $3.22$ & $1.61$ & $0.20$ & $-0.59$ & $0.50$ \\
Reptile & $\to -\infty$ & $0.19$ & $\to +\infty$ & $\to +\infty$ & $\to +\infty$ &  & $\to -\infty$ & $\to -\infty$ &  \\
Bird & $-2.98$ & $1.19$ & $0.99$ & $\to -\infty$ & $0.64$ & $0.40$ & $\to +\infty$ & $0.47$ & $\to -\infty$ \\
Other & $-0.47$ & $0.05$ & $-0.70$ & $-2.29$ & $-0.18$ & $-1.25$ & $3.04$ & $2.03$ & $0.68$ \\
\end{talltblr}
\end{table}

  \citet[Section 7.1.2]{agresti:2002} analyses data from a study of
  factors influencing the primary food choice of alligators. The
  observations correspond to 219 alligators captured in four lakes in
  Florida. The nominal response variable is the primary food type, as
  determined by volume, found in an alligator's stomach, with
  categories fish, invertebrate, reptile, bird, and other. The data
  associate primary food choice with the lake of capture (Hancock,
  Oklawaha, Trafford, George), the alligator's gender (male, female),
  and its size (at most $2.3$ metres long, greater than $2.3$ metres
  long).

  We consider a baseline-category logit model with main effects of
  size, gender and lake, and interactions between gender and lake,
  using Fish as the reference response category. The maximum
  likelihood estimates are reported in Table~\ref{tab:alli}, with
  their behaviour classified using Theorem~\ref{thm:lps} through the
  Poisson representation. Five estimates diverge to $-\infty$ and four
  to $+\infty$ along every likelihood-maximizing sequence, two are
  indeterminate, and the remaining 25 are
  finite. Figure~\ref{fig:alli} shows the profile log-likelihoods for
  the odds ratios for Reptile versus Fish as primary food choice,
  comparing Trafford with Oklawaha among males and George with Hancock
  among females. The maximum likelihood estimates of the logarithms of
  both odds ratios are classified as finite, consistent with the
  profile likelihoods.  Nevertheless, the constituent coefficient
  estimates diverge to infinity for the first comparison and are
  indeterminate for the second.

  \begin{figure}[t]
    \centering
    \includegraphics[width = \linewidth]{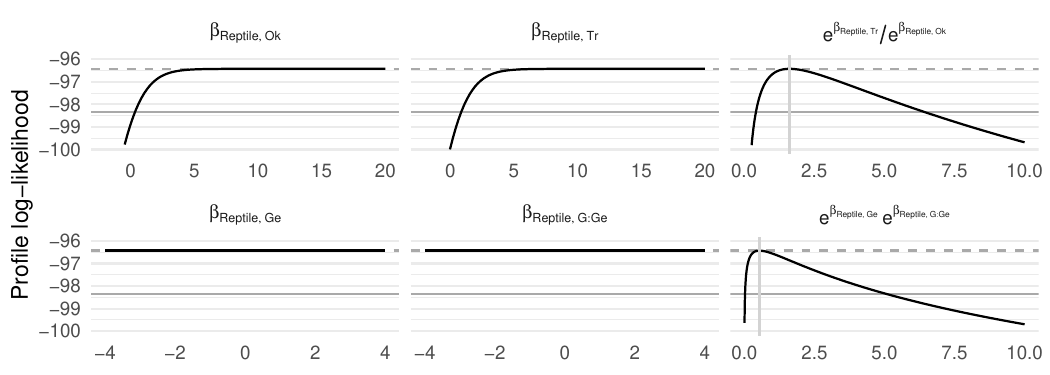}   
    \caption{Profile log-likelihoods for the baseline-category-logit
      model in Example~\ref{ex:alli}, computed using its Poisson
      representation, with parameter coding as in
      Table~\ref{tab:alli}. Top row, left to right: the Reptile
      coefficients for Ok and Tr, and the odds ratio for Reptile
      versus Fish food choice, comparing Trafford with Oklawaha among
      males. Bottom row, left to right: the Reptile coefficients for
      Ge and G:Ge, and the odds ratio for Reptile versus Fish food
      choice, comparing George with Hancock among females. Both odds
      ratios hold size fixed. The individual coefficient estimates in
      the top row diverge to positive infinity, whereas those in the
      bottom row are indeterminate; both combined effects have finite
      estimates. Dashed horizontal lines mark the log-likelihood
      supremum, solid horizontal lines indicate the cutoff for the
      definition of nominally 95\% profile likelihood confidence
      intervals, and vertical lines indicate the finite maximum
      likelihood estimates of the odds ratios, which are approximately
      1.622 and 0.542, respectively.}
    \label{fig:alli}
  \end{figure}
\end{example}

\subsection{Other models}

Adjacent-categories logit models for ordinal responses have equivalent
baseline-category logit representations
\citep[Section~7.4.1]{agresti:2002}. Each baseline-category logit can
be written as a partial sum of adjacent-categories logits, and, hence,
as a linear function of the parameters of the adjacent-categories
logit model. Hence, adjacent-categories logit models with
non-proportional, proportional or partially proportional odds are all
baseline-category logit models with suitably constructed model
matrices. The likelihoods of the Plackett-Luce model for rankings and
its extension to ties \citep{turner+etal:2020} also admit a Poisson
log-linear representation. The latter model uses the Davidson-Luce
model \citep{firth+kosmidis+turner:2019} at each choice stage. For
comparisons of two items, this reduces to Davidson's extension
\citep{davidson:1970} of the Bradley-Terry model to handle
ties. The corresponding Poisson representations have predictors linear
in the log-worth and log tie-prevalence parameters, with one nuisance
intercept per choice stage of each ranking.

Maximum partial likelihood estimates in Cox proportional hazards
regression can diverge to plus or minus infinity
\citep{heinze+schemper:2001}. With no ties, the partial likelihood has
a Poisson log-linear representation with one observation per risk-set
member, response one for the failing individual and zero otherwise,
and a nuisance intercept per risk set \citep{whitehead:1980}.

The multinomial-Poisson equivalences also arise in other specialized
modelling settings, such as capture-recapture models, conditional
logistic regression for matched sets, and two-stage case-control
studies \citep{baker:1994}.

The results of Section~\ref{sec:poisson} apply whenever the relevant
log-likelihood is recovered, up to a constant that does not depend on
the model parameters, by profiling out any added nuisance parameters
in an appropriate Poisson log-linear model that preserves the linear
combinations of interest. The resulting model matrix must have full
column rank after imposing the necessary identifiability constraints.


\section{Implications for inference}
\label{sec:implications}

Corollary~\ref{cor:profile-behaviour} links the four classifications
for the maximum likelihood estimate of linear combinations of
parameters in Theorem~\ref{thm:lps} to likelihood-based
inference. Confidence intervals or sets obtained by inverting the
profile likelihood-ratio statistic at any fixed positive cutoff are
bounded in case~\ref{ca:finite}, extend from minus infinity to a
finite point in case~\ref{ca:minus-inf}, and from a finite point to
plus infinity in case~\ref{ca:plus-inf}.  For case~\ref{ca:indet}, the
profile likelihood-ratio statistic is zero at every finite value. As a
result, inversion at any positive cutoff gives the entire real
line. Penalized likelihood procedures, such as the bias reduction
method of \citet{firth:1993} in logistic regression, can nevertheless
produce finite estimates and bounded intervals. Such uncertainty
quantification, then, reflects the interaction between the likelihood
surface and the penalty, including the effect of the latter on
nuisance parameters, and does not imply or represent any concentration
of the unpenalized profile likelihood.

These considerations are directly relevant to routine statistical
practice. For example, \citet[Section~3, Tables~3
and~4]{biosa+etal:2020} explicitly recognise separation in their
alcohol-biomarker logistic regression model and illustrate how
regularization yields finite estimates and standard errors. Applying
Theorem~\ref{thm:lps} to their model provides a detailed
characterization: all nine maximum likelihood coefficient estimates,
including the intercept, are indeterminate, so the profile likelihood
is equal to the likelihood supremum over the whole real line for each
coefficient.

The classification in Theorem~\ref{thm:lps} is also relevant to
higher-order likelihood modifications, like the modified profile
likelihood \citep{barndorff-nielsen:1986} and the adjusted profile
likelihood \citep{cox+reid:1987}. For an indeterminate combination,
the profile log-likelihood equals the log-likelihood supremum
at every finite value of the combination. Consequently, even if an
adjusted or modified profile log-likelihood is well-defined as that
profile plus an adjustment, all its variation, including any optimum
or curvature, comes from the adjustment. The interpretation and
inferential validity of such procedures in this setting require
careful justification.

Related construction issues arise with procedures for higher-order
inference based on the modified signed likelihood root $r^*$
\citep{barndorff-nielsen:1991} or approximations of those, such as
those developed for smooth transformations of the model parameters in
\citet{pierce+bellio:2017}. Their usual constructions involve
likelihood fits and information matrices whose regularity can fail
under separation, even when the combination of interest has a finite
estimate.

Finally, the classification is relevant to resampling-based techniques
for constructing inferences, such as bootstrap or hull-based
confidence procedures \citep{kuchibhotla+etal:2024}. Applying
Theorem~\ref{thm:lps} to a resampled dataset or batch requires its
model matrix to have full column rank. Even when the full-data
estimate is finite, subset estimates may be infinite or
indeterminate. For hull-based confidence, in particular, the coverage
argument for the basic interval for scalar parameters
\citep[][Section~2]{kuchibhotla+etal:2024} extends to infinite
endpoints, provided the batch estimators are independent and the
required median-bias bounds hold for the batch estimators. An
indeterminate batch estimate, on the other hand, supplies no uniquely
determined input to the hull. A conservative extension represents that
batch by the entire real line, making the resulting hull the entire
real line. Nonunique finite limits likewise require a selection rule,
although they do not result in an unbounded hull.


\section{Concluding remarks}

Detecting separation establishes that a finite maximum likelihood
estimate of the parameter vector does not exist, but does not
generally determine the classification of estimates of individual
parameters or their linear combinations. In that direction, we provide
a complete classification of maximum likelihood estimates of linear
combinations of parameters for a range of widely-used binomial-,
Poisson-, and multinomial-response generalized linear models, and many
models with relevant likelihood representations.

We expect the same classification to extend to multinomial choice
models whose systematic utilities are linear in the regression
parameters and whose utility-error differences have fixed, continuous,
everywhere positive joint densities. These include multinomial probit
models with fixed, nonsingular utility-difference covariance. After
imposing identifiability constraints, the covariate differences
comparing each observed category with every alternative define the
separation cone, as is the case for baseline-category logit models;
see \citet[Section~2.2]{sablica+hornik+rusch:2026}.

We assume a model matrix of full column rank. Any redundancy should be
resolved before applying the classification and the associated
results, for example by removing linearly dependent columns from the
model matrix. An identifiable linear combination of the parameters can
always be expressed in terms of the resulting full-rank
parameterization.

\section*{Supplementary material}

The supplementary material is available at
\url{https://github.com/ikosmidis/clelic-supplementary} and provides
the Supplementary Material document that is cross-referenced above,
and scripts to reproduce all numerical results and outputs.

\section*{Declarations}

Generative AI tools (GPT-6.1 Sol and Claude Fable 5.2) have been used
to double-check the proofs in the Supplementary Material document, and
to assist with selected aspects of the implementation, testing and
documentation for the inclusion of the classification of
the maximum likelihood estimates of linear combinations of parameters
in the detectseparation R package.

For the purpose of open access, the author has applied a Creative
Commons Attribution (CC BY) licence to any Author Accepted Manuscript
version arising from this submission.


\bibliographystyle{jss2}
\bibliography{arxiv-v0-clelic-references.bib}



\section*{Supplementary material}

# Supplementary Material document for “Classifying maximum likelihood estimates of linear combinations in binomial and Poisson regression”


Ioannis Kosmidis[*1]

[1]Department of Statistics, University of Warwick, CV4 7AL, Coventry, UK


December 10, 2026

## S1 Some lemmas

**Lemma S1 (Bounds on likelihood upper level sets):** *Under Assumption 2, for every* $c < \ell^*$*, there is a finite vector* $\boldsymbol{b}(c)$ *such that*

$$S_c = \{\boldsymbol{\beta} : \ell(\boldsymbol{\beta}) \geq c\} \subseteq P_c = \{\boldsymbol{\beta} : \boldsymbol{A}\boldsymbol{\beta} \geq \boldsymbol{b}(c)\}. \tag{S1}$$

*Every likelihood-maximizing sequence eventually belongs to* $P_c$.

*Proof.* Since $c < \ell^* \leq 0$ and $w_r > 0$, the number $\exp(c/w_r)$ belongs to $(0, 1)$. Under Assumption 2, each $q_r$ is continuous and strictly increasing onto $(0, 1)$. Hence, $b_r(c) = q_r^{-1}\{\exp(c/w_r)\}$ is finite for every $r \in \{1, \ldots, k\}$. All log-likelihood contributions are negative, so $\boldsymbol{\beta} \in S_c$ implies $w_r \log q_r([\boldsymbol{A}\boldsymbol{\beta}]_r) \geq c$ for every $r \in \{1, \ldots, k\}$. Strict monotonicity of $q_r$ then gives $[\boldsymbol{A}\boldsymbol{\beta}]_r \geq b_r(c)$ for every $r$, and hence, $S_c \subseteq P_c$.

Every likelihood-maximizing sequence eventually belongs to $S_c$ because $c < \ell^*$, and, hence, eventually belongs to $P_c$. $\square$

**Lemma S2 (Likelihood monotonicity along cone directions):** *Under Assumptions 1 and 2, for every* $\boldsymbol{\beta} \in \Re^p$, $\boldsymbol{d} \in C$*, and* $t \geq 0$*, the log-likelihood (1) satisfies*

$$\ell(\boldsymbol{\beta} + t\boldsymbol{d}) \geq \ell(\boldsymbol{\beta}) \,.$$

*As a result, if* $\{\boldsymbol{\beta}^{(m)}\}$ *is a likelihood-maximizing sequence and* $\boldsymbol{d}^{(m)} \in C$ *for every* $m$*, then* $\{\boldsymbol{\beta}^{(m)} + \boldsymbol{d}^{(m)}\}$ *is also a likelihood-maximizing sequence. Moreover,* $\ell(\boldsymbol{\beta} + t\boldsymbol{d}) > \ell(\boldsymbol{\beta})$ *whenever* $\boldsymbol{d} \in C$ *is nonzero and* $t > 0$.

*Proof.* For $\boldsymbol{d} \in C$ and $t \geq 0$, the definition of $C$ gives $\boldsymbol{A}(\boldsymbol{\beta} + t\boldsymbol{d}) = \boldsymbol{A}\boldsymbol{\beta} + t\boldsymbol{A}\boldsymbol{d} \geq \boldsymbol{A}\boldsymbol{\beta}$. Thus every signed predictor increases or remains unchanged. Since each log-likelihood contribution in (1) is nondecreasing in its signed predictor,

$$\ell(\boldsymbol{\beta} + t\boldsymbol{d}) = \sum_{r=1}^{k} w_r \log q_r([\boldsymbol{A}\boldsymbol{\beta}]_r + t[\boldsymbol{A}\boldsymbol{d}]_r) \geq \ell(\boldsymbol{\beta}) \,.$$


[*]ioannis.kosmidis@warwick.ac.uk

For a likelihood-maximizing sequence $\{\boldsymbol{\beta}^{(m)}\}$ and $\boldsymbol{d}^{(m)} \in C$, the non-strict inequality gives

$$\ell(\boldsymbol{\beta}^{(m)}) \leq \ell(\boldsymbol{\beta}^{(m)} + \boldsymbol{d}^{(m)}) \leq \ell^* \,.$$

Hence, $\ell(\boldsymbol{\beta}^{(m)} + \boldsymbol{d}^{(m)}) \to \ell^*$.

Finally, since $\boldsymbol{A}$ has full column rank, every nonzero $\boldsymbol{d} \in C$ has at least one strictly positive signed margin. By strict monotonicity, the corresponding log-likelihood contribution strictly increases when $t > 0$, while all other contributions are nondecreasing. As a result,

$$\ell(\boldsymbol{\beta} + t\boldsymbol{d}) > \ell(\boldsymbol{\beta}) \qquad (t > 0) \,.$$

$\square$

**Lemma S3 (Divergence of signed predictors):** *Under Assumption 2, if* $[\boldsymbol{A}\boldsymbol{d}]_r > 0$ *for some* $\boldsymbol{d} \in C$ *and some* $r$*, then*

$$[\boldsymbol{A}\boldsymbol{\beta}^{(m)}]_r \longrightarrow +\infty$$

*along every likelihood-maximizing sequence* $\{\boldsymbol{\beta}^{(m)}\}$*.*

*Proof.* Fix $\boldsymbol{d} \in C$ and $r$ with $h = [\boldsymbol{A}\boldsymbol{d}]_r > 0$, and take any likelihood-maximizing sequence $\{\boldsymbol{\beta}^{(m)}\}$. Assume that $[\boldsymbol{A}\boldsymbol{\beta}^{(m)}]_r$ does not tend to $+\infty$. Then, some subsequence is bounded above by a finite constant $B$. Fix $c < \ell^*$. By Lemma S1, for all sufficiently large indices along this subsequence, we have

$$b_r(c) \leq [\boldsymbol{A}\boldsymbol{\beta}^{(m)}]_r \leq B \,.$$

Continuity and strict monotonicity of $q_r$ give

$$\epsilon = \min_{u \in [b_r(c), B]} w_r \{\log q_r(u + h) - \log q_r(u)\} > 0 \,. \tag{S2}$$

All other log-likelihood contributions are nondecreasing along $\boldsymbol{d}$. Hence, along this subsequence,

$$0 < \epsilon \leq \ell(\boldsymbol{\beta}^{(m)} + \boldsymbol{d}) - \ell(\boldsymbol{\beta}^{(m)}) \leq \ell^* - \ell(\boldsymbol{\beta}^{(m)}) \longrightarrow 0 \,,$$

which is a contradiction. $\square$

Lemma S4 is a special case of Farkas' lemma as stated, for example, in Nocedal and Wright (2006, Lemma 12.4), adapted to the notation and setting of the main text.

**Lemma S4 (Farkas' lemma):** *Let* $\boldsymbol{A} \in \Re^{k \times p}$ *and* $\boldsymbol{a} \in \Re^p$*. Then* $\boldsymbol{a}^\top \boldsymbol{d} \geq 0$ *for every* $\boldsymbol{d} \in \Re^p$ *satisfying* $\boldsymbol{A}\boldsymbol{d} \geq 0$ *if and only if* $\boldsymbol{a} = \boldsymbol{A}^\top \boldsymbol{\lambda}$ *for some* $\boldsymbol{\lambda} \in \Re^k$ *with* $\boldsymbol{\lambda} \geq 0$*.*

# S2 Separation and finiteness

**Theorem S1 (Existence of a finite maximizer):** *Under Assumption 1 and 2, the log-likelihood (1) attains its supremum at a finite parameter vector if and only if there is overlap. Equivalently, separation occurs if and only if no finite maximizing parameter vector exists. Under overlap, every upper level set* $S_c$ *with* $c < \ell^*$ *is nonempty and compact.*

*Proof.* First, we show that separation implies that there is no finite maximizer, and, then, that overlap implies a finite maximizer.

**Separation rules out a finite maximizer.** Suppose that $C \neq \{0\}$, and choose $\boldsymbol{d} \in C \setminus \{0\}$. By Lemma S2,

$$\ell(\boldsymbol{\beta} + t\boldsymbol{d}) > \ell(\boldsymbol{\beta}) \qquad (t > 0) \,,$$

for every finite $\boldsymbol{\beta}$. As a result, no finite parameter vector can maximize the likelihood.

**Overlap implies a finite maximizer.** Suppose that $C = \{0\}$, fix $c < \ell^*$, and consider $S_c$. By Lemma S1, $S_c \subseteq P_c$. Suppose that $S_c$ is unbounded. Then, there is a sequence $\boldsymbol{\beta}^{(m)} \in S_c$ with $\|\boldsymbol{\beta}^{(m)}\| \to \infty$. Setting $\bar{\boldsymbol{\beta}}^{(m)} = \boldsymbol{\beta}^{(m)}/\|\boldsymbol{\beta}^{(m)}\|$, the compactness of the unit sphere gives that some subsequence of $\bar{\boldsymbol{\beta}}^{(m)}$ converges to a vector $\boldsymbol{d}$ with $\|\boldsymbol{d}\| = 1$. Dividing $\boldsymbol{A}\boldsymbol{\beta}^{(m)} \geq \boldsymbol{b}(c)$ by $\|\boldsymbol{\beta}^{(m)}\|$ gives

$$\boldsymbol{A}\bar{\boldsymbol{\beta}}^{(m)} \geq \frac{\boldsymbol{b}(c)}{\|\boldsymbol{\beta}^{(m)}\|} \,.$$

Taking limits along the convergent subsequence yields $\boldsymbol{A}\boldsymbol{d} \geq 0$. Thus $\boldsymbol{d} \in C$ and $\boldsymbol{d} \neq 0$, contradicting $C = \{0\}$.

It follows that $S_c$ is bounded. It is nonempty because $c < \ell^*$, and is also closed because $\ell$ is continuous. So, $S_c$ is compact. Also, the log-likelihood attains a maximum on $S_c$. This is a global maximum because every point outside $S_c$ has log-likelihood less than $c$. $\square$

Two useful corollaries of the preceding results are Corollary S1.1, which shows that under separation every likelihood maximizing sequence must have norm tending to infinity, and Corollary S1.2, which shows that if there is overlap and the inverse link function and its complement are strictly log-concave, then the likelihood maximizer is unique.

**Corollary S1.1 (Maximizing sequences under separation):** *Under separation, every likelihood-maximizing sequence $\{\boldsymbol{\beta}^{(m)}\}$, satisfying $\ell(\boldsymbol{\beta}^{(m)}) \to \ell^*$, has $\|\boldsymbol{\beta}^{(m)}\| \to \infty$.*

*Proof.* Under separation, choose $\boldsymbol{d} \in C \setminus \{\boldsymbol{0}_p\}$. Since $\boldsymbol{A}$ has full column rank, $\boldsymbol{A}\boldsymbol{d} \neq \boldsymbol{0}_k$. All its components are nonnegative, so $[\boldsymbol{A}\boldsymbol{d}]_r > 0$ for some $r \in \{1, \ldots, k\}$. Then, Lemma S3 gives

$$[\boldsymbol{A}\boldsymbol{\beta}^{(m)}]_r \longrightarrow +\infty$$

along every likelihood-maximizing sequence. This forces $\|\boldsymbol{\beta}^{(m)}\| \to \infty$. Otherwise, a bounded subsequence of the parameter vectors would give a bounded subsequence of the signed predictors, which is a contradiction. $\square$

**Corollary S1.2 (Uniqueness under overlap):** *Suppose that there is overlap and that both $\log G(u)$ and $\log(1 - G(u))$ are strictly concave. Then, the finite maximizing parameter vector is unique.*

*Proof.* Each function $\log q_r(u)$ is strictly concave. Furthermore, distinct parameter vectors give different signed predictors in at least one row because $\boldsymbol{A}$ has full column rank. The corresponding log-likelihood contribution satisfies a strict concavity inequality, while all other contributions satisfy the non-strict inequality. Hence, $\ell$ is strictly concave, and the maximizer whose existence is established in Theorem S1 is unique. $\square$

Theorem S2 characterizes the likelihood supremum under complete separation, quasi-complete separation and overlap.

**Theorem S2 (Separation and the likelihood supremum):** *Complete separation occurs if and only if $\ell^* = 0$. As a result, $\ell^* < 0$ if and only if there is quasi-complete separation or overlap.*

*Proof.* Suppose first that $\boldsymbol{A}\boldsymbol{d} > 0$ for some $\boldsymbol{d}$. For any fixed finite $\boldsymbol{\beta}$, every signed predictor $[\boldsymbol{A}\boldsymbol{\beta}]_r + t[\boldsymbol{A}\boldsymbol{d}]_r$ tends to $+\infty$ as $t \to \infty$. Hence,

$$\ell(\boldsymbol{\beta} + t\boldsymbol{d}) = \sum_{r=1}^{k} w_r \log q_r([\boldsymbol{A}\boldsymbol{\beta}]_r + t[\boldsymbol{A}\boldsymbol{d}]_r) \longrightarrow 0 \,.$$

Since $\ell \leq 0$, it follows that $\ell^* = 0$.

Conversely, suppose that $\ell^* = 0$, and choose a maximizing sequence $\{\boldsymbol{\beta}^{(m)}\}$. Each contribution to $\ell$ is negative, so $w_r \log q_r([\boldsymbol{A}\boldsymbol{\beta}^{(m)}]_r) \to 0$ $(r = 1, \ldots, k)$. Thus $q_r([\boldsymbol{A}\boldsymbol{\beta}^{(m)}]_r) \to 1$, which forces $[\boldsymbol{A}\boldsymbol{\beta}^{(m)}]_r \to +\infty$ for each $r$. There are finitely many rows, so $\boldsymbol{A}\boldsymbol{\beta}^{(m)} > 0$ for all sufficiently large $m$. Such a vector supplies a strictly separating direction, establishing complete separation.

The final assertion follows because overlap, complete separation and quasi-complete separation are mutually exclusive and exhaustive. $\square$

# S3 Proof of Theorem 1

## Proof of Theorem 1 (a)

Suppose first that $L_{\boldsymbol{a}} = 0 = U_{\boldsymbol{a}}$. Since $C$ is a cone, every direction in $C$ can be scaled into $[-1, 1]^p$. Hence,

$$\boldsymbol{a}^\top \boldsymbol{d} = 0\,, \qquad \boldsymbol{d} \in C\,.$$

Applying Lemma S4 to $\boldsymbol{a}$ and $-\boldsymbol{a}$ gives componentwise nonnegative vectors $\boldsymbol{\lambda}_+$ and $\boldsymbol{\lambda}_-$ such that

$$\boldsymbol{a} = \boldsymbol{A}^\top \boldsymbol{\lambda}_+\,, \qquad -\boldsymbol{a} = \boldsymbol{A}^\top \boldsymbol{\lambda}_-\,.$$

Fix $c < \ell^*$, and let $P_c$ be as in Lemma S1. For every $\boldsymbol{\beta} \in P_c$, componentwise nonnegativity of $\boldsymbol{\lambda}_+$ and $\boldsymbol{\lambda}_-$ gives

$$\begin{aligned}
\boldsymbol{a}^\top \boldsymbol{\beta} = \boldsymbol{\lambda}_+^\top \boldsymbol{A}\boldsymbol{\beta} &\geq \boldsymbol{\lambda}_+^\top \boldsymbol{b}(c)\,, \\
-\boldsymbol{a}^\top \boldsymbol{\beta} = \boldsymbol{\lambda}_-^\top \boldsymbol{A}\boldsymbol{\beta} &\geq \boldsymbol{\lambda}_-^\top \boldsymbol{b}(c)\,.
\end{aligned}$$

As a result,

$$\boldsymbol{\lambda}_+^\top \boldsymbol{b}(c) \leq \boldsymbol{a}^\top \boldsymbol{\beta} \leq -\boldsymbol{\lambda}_-^\top \boldsymbol{b}(c)\,. \tag{S3}$$

Both bounds are finite and independent of $\boldsymbol{\beta}$. Every likelihood-maximizing sequence eventually belongs to $P_c$, so its corresponding sequence of values of $\theta = \boldsymbol{a}^\top \boldsymbol{\beta}$ is bounded.

Conversely, suppose that the values of $\theta$ are bounded along every likelihood-maximizing sequence. If $L_{\boldsymbol{a}} < 0$ or $U_{\boldsymbol{a}} > 0$, there exists $\boldsymbol{d} \in C$ with $\boldsymbol{a}^\top \boldsymbol{d} \neq 0$. Take any likelihood-maximizing sequence $\{\boldsymbol{\beta}^{(m)}\}$, and set

$$t_m = \frac{m + |\boldsymbol{a}^\top \boldsymbol{\beta}^{(m)}|}{|\boldsymbol{a}^\top \boldsymbol{d}|}\,.$$

Each $t_m$ is finite and nonnegative. The reverse triangle inequality gives

$$\left|\boldsymbol{a}^\top \big(\boldsymbol{\beta}^{(m)} + t_m \boldsymbol{d}\big)\right| \geq t_m |\boldsymbol{a}^\top \boldsymbol{d}| - |\boldsymbol{a}^\top \boldsymbol{\beta}^{(m)}| = m\,.$$

By Lemma S2, $\{\boldsymbol{\beta}^{(m)} + t_m \boldsymbol{d}\}$ is also a likelihood-maximizing sequence, but its values of $\theta$ are unbounded, which is a contradiction. Since $L_{\boldsymbol{a}} \leq 0 \leq U_{\boldsymbol{a}}$, it follows that $L_{\boldsymbol{a}} = 0 = U_{\boldsymbol{a}}$.

## Proof of Theorem 1 (b)

Suppose first that $L_{\boldsymbol{a}} < 0 = U_{\boldsymbol{a}}$. Since $C$ is a cone, $U_{\boldsymbol{a}} = 0$ implies that $\boldsymbol{a}^\top \boldsymbol{d} \leq 0$ for every $\boldsymbol{d} \in C$. Lemma S4 then gives

$$-\boldsymbol{a} = \boldsymbol{A}^\top \boldsymbol{\lambda} \tag{S4}$$

for some componentwise nonnegative vector $\boldsymbol{\lambda}$. Since $L_{\boldsymbol{a}} < 0$, there exists $\boldsymbol{d} \in C$ with $\boldsymbol{a}^\top \boldsymbol{d} < 0$. As a result,

$$0 < -\boldsymbol{a}^\top \boldsymbol{d} = \boldsymbol{\lambda}^\top \boldsymbol{A}\boldsymbol{d} = \sum_{r=1}^{k} \lambda_r [\boldsymbol{A}\boldsymbol{d}]_r\,. \tag{S5}$$

Every term is nonnegative, so some $r^* \in \{1, \ldots, k\}$ satisfies both $\lambda_{r^*} > 0$ and $[\boldsymbol{A}\boldsymbol{d}]_{r^*} > 0$.

Take any likelihood-maximizing sequence $\{\boldsymbol{\beta}^{(m)}\}$ and fix $c < \ell^*$. Lemma S3 gives

$$[\boldsymbol{A}\boldsymbol{\beta}^{(m)}]_{r^*} \longrightarrow +\infty\,.$$

Lemma S1 bounds all other signed predictors below for sufficiently large $m$. Hence,

$$\begin{aligned}
-\boldsymbol{a}^\top \boldsymbol{\beta}^{(m)} &= \sum_{r=1}^{k} \lambda_r [\boldsymbol{A}\boldsymbol{\beta}^{(m)}]_r \\
&\geq \lambda_{r^*} [\boldsymbol{A}\boldsymbol{\beta}^{(m)}]_{r^*} + \sum_{r \neq r^*} \lambda_r b_r(c) \longrightarrow +\infty\,.
\end{aligned}$$

Thus $\boldsymbol{a}^\top \boldsymbol{\beta}^{(m)} \to -\infty$ along every likelihood-maximizing sequence.

Conversely, suppose that $\boldsymbol{a}^\top \boldsymbol{\beta}^{(m)} \to -\infty$ along every likelihood-maximizing sequence. If $U_{\boldsymbol{a}} > 0$, there exists $\boldsymbol{d} \in C$ with $\boldsymbol{a}^\top \boldsymbol{d} > 0$. Starting from any likelihood-maximizing sequence $\{\boldsymbol{\beta}^{(m)}\}$, set

$$t_m = \frac{m + |\boldsymbol{a}^\top \boldsymbol{\beta}^{(m)}|}{\boldsymbol{a}^\top \boldsymbol{d}}\,, \qquad \widetilde{\boldsymbol{\beta}}^{(m)} = \boldsymbol{\beta}^{(m)} + t_m \boldsymbol{d}\,.$$

Each $t_m$ is finite and nonnegative. By Lemma S2, $\{\widetilde{\boldsymbol{\beta}}^{(m)}\}$ is also a likelihood-maximizing sequence. But

$$\boldsymbol{a}^\top \widetilde{\boldsymbol{\beta}}^{(m)} = \boldsymbol{a}^\top \boldsymbol{\beta}^{(m)} + m + |\boldsymbol{a}^\top \boldsymbol{\beta}^{(m)}| \geq m\,,$$

contradicting the assumed divergence to $-\infty$. So, $U_{\boldsymbol{a}} = 0$. If also $L_{\boldsymbol{a}} = 0$, the proof of Case (a) implies boundedness along every likelihood-maximizing sequence, which is again a contradiction. Hence $L_{\boldsymbol{a}} < 0 = U_{\boldsymbol{a}}$.

## Proof of Theorem 1 (c)

We apply Case (b) to the linear combination $-\theta = (-\boldsymbol{a})^\top \boldsymbol{\beta}$. Since

$$L_{-\boldsymbol{a}} = -U_{\boldsymbol{a}}\,, \qquad U_{-\boldsymbol{a}} = -L_{\boldsymbol{a}}\,,$$

the condition $L_{-\boldsymbol{a}} < 0 = U_{-\boldsymbol{a}}$ is equivalent to $L_{\boldsymbol{a}} = 0 < U_{\boldsymbol{a}}$. Hence $\theta$ diverges to $+\infty$ along every likelihood-maximizing sequence if and only if $L_{\boldsymbol{a}} = 0 < U_{\boldsymbol{a}}$.

## Proof of Theorem 1 (d)

Suppose first that $L_{\boldsymbol{a}} < 0 < U_{\boldsymbol{a}}$. Choose $\boldsymbol{d}^+, \boldsymbol{d}^- \in C$ such that

$$\boldsymbol{a}^\top \boldsymbol{d}^+ > 0\,, \qquad \boldsymbol{a}^\top \boldsymbol{d}^- < 0\,.$$

Take any likelihood-maximizing sequence $\{\boldsymbol{\beta}^{(m)}\}$ and any prescribed sequence of real values $\{c_m\}$. Define

$$\widetilde{\boldsymbol{\beta}}^{(m)} = \begin{cases}
\boldsymbol{\beta}^{(m)} + \dfrac{c_m - \boldsymbol{a}^\top \boldsymbol{\beta}^{(m)}}{\boldsymbol{a}^\top \boldsymbol{d}^+} \boldsymbol{d}^+\,, & c_m \geq \boldsymbol{a}^\top \boldsymbol{\beta}^{(m)}\,, \\[2ex]
\boldsymbol{\beta}^{(m)} + \dfrac{c_m - \boldsymbol{a}^\top \boldsymbol{\beta}^{(m)}}{\boldsymbol{a}^\top \boldsymbol{d}^-} \boldsymbol{d}^-, & c_m < \boldsymbol{a}^\top \boldsymbol{\beta}^{(m)}\,.
\end{cases}$$

In either case, the scalar multiplying the cone direction is nonnegative, so $\widetilde{\boldsymbol{\beta}}^{(m)} - \boldsymbol{\beta}^{(m)} \in C$, and

$$\boldsymbol{a}^\top \widetilde{\boldsymbol{\beta}}^{(m)} = c_m\,.$$

By Lemma S2, $\{\widetilde{\boldsymbol{\beta}}^{(m)}\}$ is also a likelihood-maximizing sequence, realizing the prescribed values $\{c_m\}$.

Conversely, suppose that any prescribed sequence of real values can be realized along a likelihood-maximizing sequence. This holds, for example, for $c_m = (-1)^m m$, which is unbounded, alternating between increasingly large positive and negative values, and does not tend to either signed infinity. The results proved in Cases (a), (b), and (c) exclude $L_{\boldsymbol{a}} = 0 = U_{\boldsymbol{a}}$, $L_{\boldsymbol{a}} < 0 = U_{\boldsymbol{a}}$, and $L_{\boldsymbol{a}} = 0 < U_{\boldsymbol{a}}$, respectively. Since $L_{\boldsymbol{a}} \leq 0 \leq U_{\boldsymbol{a}}$, it must be the case that $L_{\boldsymbol{a}} < 0 < U_{\boldsymbol{a}}$.

# S4 Proof of Corollary 1.1

Since $\boldsymbol{a} \neq \mathbf{0}_p$, $\ell_{(\theta)}(t)$ is finite for every $t \in \Re$, and $\sup_{t \in \Re} \ell_{(\theta)}(t) = \ell^*$.

## S4.1 Proof of Corollary 1.1 (a)

Suppose first that $L_{\boldsymbol{a}} = 0 = U_{\boldsymbol{a}}$. By (S1) and (S3), for every $c < \ell^*$, the values of $\boldsymbol{a}^\top \boldsymbol{\beta}$ are uniformly bounded on $S_c$. Hence $\ell_{(\theta)}(t) \leq c$ for all sufficiently large $|t|$. Since $c < \ell^*$ is arbitrary, $\ell_{(\theta)}(t) \to -\infty$ as $|t| \to \infty$.

## S4.2 Proof of Corollary 1.1 (b)

Suppose that $L_{\boldsymbol{a}} < 0 = U_{\boldsymbol{a}}$. Using (S4) and (S5), choose $\boldsymbol{\lambda} \geq \mathbf{0}$ and $\boldsymbol{d} \in C$ satisfying

$$-\boldsymbol{a} = \boldsymbol{A}^\top \boldsymbol{\lambda}\,, \qquad \boldsymbol{a}^\top \boldsymbol{d} = -1\,,$$

with $\lambda_r > 0$ and $[\boldsymbol{A}\boldsymbol{d}]_r > 0$ for some row $r$. Here $\boldsymbol{d}$ has been rescaled without changing its membership in $C$.

Fix $t_1 < t_2$ and $c < \ell_{(\theta)}(t_2)$. For every $\boldsymbol{\beta} \in S_c$ satisfying $\boldsymbol{a}^\top \boldsymbol{\beta} = t_2$, (S1) gives

$$b_r(c) \leq [\boldsymbol{A}\boldsymbol{\beta}]_r \leq \frac{-t_2 - \sum_{s \neq r} \lambda_s b_s(c)}{\lambda_r} = B\,.$$

Applying (S2) with this $B$ and $h = (t_2 - t_1)[\boldsymbol{A}\boldsymbol{d}]_r > 0$ gives an $\epsilon > 0$, independent of $\boldsymbol{\beta}$, such that

$$\ell\big(\boldsymbol{\beta} + (t_2 - t_1)\boldsymbol{d}\big) \geq \ell(\boldsymbol{\beta}) + \epsilon\,.$$

We have that $\boldsymbol{a}^\top \{\boldsymbol{\beta} + (t_2 - t_1)\boldsymbol{d}\} = t_1$. Taking suprema over these $\boldsymbol{\beta}$, and using $c < \ell_{(\theta)}(t_2)$ gives

$$\ell_{(\theta)}(t_1) \geq \ell_{(\theta)}(t_2) + \epsilon > \ell_{(\theta)}(t_2)\,.$$

Thus $\ell_{(\theta)}$ is strictly decreasing. Since its supremum is $\ell^*$, it follows that $\ell_{(\theta)}(t) \to \ell^*$ as $t \to -\infty$, and $\ell_{(\theta)}(t) < \ell^*$ at every finite $t$.

For the other tail, for any $c < \ell^*$, (S4) and (S1) give

$$\boldsymbol{a}^\top \boldsymbol{\beta} \leq -\boldsymbol{\lambda}^\top \boldsymbol{b}(c)\,, \qquad \boldsymbol{\beta} \in S_c\,.$$

Hence, $\ell_{(\theta)}(t) \leq c$ whenever $t > -\boldsymbol{\lambda}^\top \boldsymbol{b}(c)$, proving that $\ell_{(\theta)}(t) \to -\infty$ as $t \to +\infty$.

## S4.3 Proof of Corollary 1.1 (c)

The case $L_{\boldsymbol{a}} = 0 < U_{\boldsymbol{a}}$ follows by replacing $\boldsymbol{a}$ with $-\boldsymbol{a}$, using $L_{-\boldsymbol{a}} = -U_{\boldsymbol{a}}$, $U_{-\boldsymbol{a}} = -L_{\boldsymbol{a}}$, and $\ell_{(-\theta)}(t) = \ell_{(\theta)}(-t)$.

### S4.4 Proof of Corollary 1.1 (d)

Finally, if $L_{\boldsymbol{a}} < 0 < U_{\boldsymbol{a}}$, for every fixed $t$, Theorem 1 supplies a likelihood-maximizing sequence satisfying $\boldsymbol{a}^\top \boldsymbol{\beta}^{(m)} = t$ for every $m$. Hence,

$$\ell^* \geq \ell_{(\theta)}(t) \geq \ell(\boldsymbol{\beta}^{(m)}) \longrightarrow \ell^* \,,$$

which gives $\ell_{(\theta)}(t) = \ell^*$.

## S5 Proof of Corollary 1.2

*Proof.* The result is immediate if $\boldsymbol{a} = \boldsymbol{0}_p$, so suppose that $\boldsymbol{a} \neq \boldsymbol{0}_p$. As in the proof of Case (a), there are componentwise nonnegative vectors $\boldsymbol{\lambda}_+$ and $\boldsymbol{\lambda}_-$ satisfying

$$\boldsymbol{a} = \boldsymbol{A}^\top \boldsymbol{\lambda}_+ \,, \qquad -\boldsymbol{a} = \boldsymbol{A}^\top \boldsymbol{\lambda}_- \,.$$

Fix $c < \ell^*$, and let $S = \{r : (\boldsymbol{\lambda}_+)_r > 0\}$. For every $\boldsymbol{\beta} \in P_c$, the bounds in the proof of Case (a) give

$$\boldsymbol{a}^\top \boldsymbol{\beta} = \sum_{r=1}^{k} (\boldsymbol{\lambda}_+)_r [\boldsymbol{A}\boldsymbol{\beta}]_r \leq -\boldsymbol{\lambda}_-^\top \boldsymbol{b}(c) = B(c) \,.$$

Since $\boldsymbol{A}\boldsymbol{\beta} \geq \boldsymbol{b}(c)$, it follows that, for every $r \in S$,

$$b_r(c) \leq [\boldsymbol{A}\boldsymbol{\beta}]_r \leq \frac{B(c) - \sum_{s \neq r} (\boldsymbol{\lambda}_+)_s b_s(c)}{(\boldsymbol{\lambda}_+)_r} \,.$$

Thus the signed predictors indexed by $S$ are uniformly bounded on $P_c$. By Lemma S1, every likelihood-maximizing sequence eventually belongs to $P_c$. Hence, along each likelihood-maximizing sequence, the vector of signed predictors indexed by $S$ has a subsequence that converges to a finite vector.

Suppose that two different vectors can be obtained as limits in this way, possibly from different likelihood-maximizing sequences. We can choose two likelihood-maximizing sequences, $\{\boldsymbol{\beta}^{(m)}\}$ and $\{\boldsymbol{\beta}'^{(m)}\}$, along which at least one of the signed predictors indexed by $S$ has different limits. Thus, for some $r^* \in S$,

$$[\boldsymbol{A}\boldsymbol{\beta}^{(m)}]_{r^*} \longrightarrow u \,, \qquad [\boldsymbol{A}\boldsymbol{\beta}'^{(m)}]_{r^*} \longrightarrow v \,, \qquad u \neq v \,.$$

Every function $w_r \log q_r$ is strictly concave.

For row $r^*$, strict concavity makes its contribution at $(u + v)/2$ strictly greater than the average of its contributions at $u$ and $v$. By continuity, the corresponding difference along the two sequences is at least some fixed $\epsilon > 0$ for all sufficiently large $m$. For every other row, concavity makes this difference nonnegative. So, for all sufficiently large $m$,

$$\ell\left(\frac{\boldsymbol{\beta}^{(m)} + \boldsymbol{\beta}'^{(m)}}{2}\right) \geq \frac{\ell(\boldsymbol{\beta}^{(m)}) + \ell(\boldsymbol{\beta}'^{(m)})}{2} + \epsilon \,.$$

The right-hand side tends to $\ell^* + \epsilon$, contradicting the definition of $\ell^*$.

Hence, every convergent subsequence of these predictor vectors has the same finite limit, including subsequences from different likelihood-maximizing sequences. Since the predictor vectors are bounded, they converge to that common limit along every likelihood-maximizing sequence. The same is then true of

$$\boldsymbol{a}^\top \boldsymbol{\beta}^{(m)} = \sum_{r \in S} (\boldsymbol{\lambda}_+)_r [\boldsymbol{A}\boldsymbol{\beta}^{(m)}]_r \,,$$

establishing the result. $\square$

# S6 Lemmas for the application of Theorem 1 to Poisson regression

**Lemma S5 (Bounds on likelihood upper level sets):** *Under Assumption 4, for every* $c < \ell^*_{(\mathrm{P})}$*, there is a finite vector* $\boldsymbol{b}(c)$ *such that*

$$S_{(\mathrm{P}),c} = \{\boldsymbol{\beta} : \ell_{(\mathrm{P})}(\boldsymbol{\beta}) \geq c\} \subseteq P_{(\mathrm{P}),c} = \{\boldsymbol{\beta} : \boldsymbol{A}_{(\mathrm{P})}\boldsymbol{\beta} \geq \boldsymbol{b}(c)\}\,. \tag{S6}$$

*Every likelihood-maximizing sequence eventually belongs to* $P_{(\mathrm{P}),c}$*.*

*Proof.* Let $g_i(t) = y_i \log h(t) - h(t)$. Under Assumption 4, the functions $g_i(t) = y_i \log h(t) - h(t)$ are continuous, with the following tail behaviour. For $y_i = 0$, $g_i(t)$ converges to zero as $t \to -\infty$ and diverges to $-\infty$ as $t \to +\infty$. For $y_i > 0$, $g_i(t)$ diverges to $-\infty$ as either $t \to -\infty$ or $t \to +\infty$. So, $M_i = \sup_t g_i(t) < \infty$ for every $i \in \{1, \ldots, n\}$, and, for $\boldsymbol{\beta} \in S_{(\mathrm{P}),c}$,

$$g_i(\eta_i) = \ell_{(\mathrm{P})}(\boldsymbol{\beta}) - \sum_{r \neq i} g_r(\eta_r) \geq c - \sum_{r \neq i} M_r\,.$$

Thus every contribution is bounded below on $S_{(\mathrm{P}),c}$.

The lower bounds, together with the tail limits above, imply that there exist finite constants $a_i(c)$ and $q_i(c)$ for $y_i > 0$, and $z_i(c)$ for $y_i = 0$, such that, throughout $S_{(\mathrm{P}),c}$,

$$\begin{cases} a_i(c) \leq \boldsymbol{x}_i^\top \boldsymbol{\beta} + o_i \leq q_i(c), & y_i > 0, \\ \boldsymbol{x}_i^\top \boldsymbol{\beta} + o_i \leq z_i(c), & y_i = 0. \end{cases}$$

Subtracting the fixed finite offsets and reversing the upper inequalities gives

$$\begin{cases} \boldsymbol{x}_i^\top \boldsymbol{\beta} \geq a_i(c) - o_i\,, & y_i > 0\,, \\ -\boldsymbol{x}_i^\top \boldsymbol{\beta} \geq o_i - q_i(c)\,, & y_i > 0\,, \\ -\boldsymbol{x}_i^\top \boldsymbol{\beta} \geq o_i - z_i(c)\,, & y_i = 0\,. \end{cases}$$

Stacking these lower bounds in the order of the blocks $\boldsymbol{X}_+$, $-\boldsymbol{X}_+$, and $-\boldsymbol{X}_0$ gives a finite vector $\boldsymbol{b}(c)$ satisfying $\boldsymbol{A}_{(\mathrm{P})}\boldsymbol{\beta} \geq \boldsymbol{b}(c)$. Hence, $S_{(\mathrm{P}),c} \subseteq P_{(\mathrm{P}),c}$.

Every likelihood-maximizing sequence eventually belongs to $S_{(\mathrm{P}),c}$ because $c < \ell^*_{(\mathrm{P})}$, and hence eventually belongs to $P_{(\mathrm{P}),c}$. $\square$

**Lemma S6 (Likelihood monotonicity along cone directions):** *Under Assumptions 3 and 4, for every* $\boldsymbol{\beta} \in \Re^p$*,* $\boldsymbol{d} \in C_{(\mathrm{P})}$*, and* $t \geq 0$*, the log-likelihood (5) satisfies*

$$\ell_{(\mathrm{P})}(\boldsymbol{\beta} + t\boldsymbol{d}) \geq \ell_{(\mathrm{P})}(\boldsymbol{\beta})\,.$$

*As a result, if* $\{\boldsymbol{\beta}^{(m)}\}$ *is a likelihood-maximizing sequence and* $\boldsymbol{d}^{(m)} \in C_{(\mathrm{P})}$ *for every* $m$*, then* $\{\boldsymbol{\beta}^{(m)} + \boldsymbol{d}^{(m)}\}$ *is also a likelihood-maximizing sequence. Moreover,* $\ell_{(\mathrm{P})}(\boldsymbol{\beta} + t\boldsymbol{d}) > \ell_{(\mathrm{P})}(\boldsymbol{\beta})$ *whenever* $\boldsymbol{d} \in C_{(\mathrm{P})}$ *is nonzero and* $t > 0$*.*

*Proof.* If $\boldsymbol{d} \in C_{(\mathrm{P})}$, then $\boldsymbol{x}_i^\top \boldsymbol{d} = 0$ when $y_i > 0$ and $\boldsymbol{x}_i^\top \boldsymbol{d} \leq 0$ when $y_i = 0$. Hence, along $\boldsymbol{\beta} + t\boldsymbol{d}$, the contributions to the log-likelihood (5) from positive counts remain unchanged and those from zero counts cannot decrease because the linear predictors do not increase and $h(\cdot)$ is strictly increasing by Assumption 4. Hence,

$$\ell_{(\mathrm{P})}(\boldsymbol{\beta} + t\boldsymbol{d}) - \ell_{(\mathrm{P})}(\boldsymbol{\beta}) = \sum_{i:y_i=0} \{h(\eta_i) - h(\eta_i + t\boldsymbol{x}_i^\top \boldsymbol{d})\} \geq 0\,.$$

By Assumption 3, there is no nonzero $\boldsymbol{d}$ that satisfies $\boldsymbol{X}\boldsymbol{d} = \boldsymbol{0}_n$. So, for a nonzero $\boldsymbol{d} \in C_{(\mathrm{P})}$, it must hold that $\boldsymbol{x}_i^\top \boldsymbol{d} < 0$ for at least one zero count. Since $h(\cdot)$ is strictly increasing, $\ell_{(\mathrm{P})}(\boldsymbol{\beta} + t\boldsymbol{d}) > \ell_{(\mathrm{P})}(\boldsymbol{\beta})$ for any $t > 0$.

Finally, preservation of likelihood-maximizing sequences follows from the same sandwich argument as in the proof of Lemma S2.

$\square$

**Lemma S7 (Divergence of signed predictors):** *Under Assumption 4, if $[\boldsymbol{A}_{(\mathrm{P})}\boldsymbol{d}]_r > 0$ for some $\boldsymbol{d} \in C_{(\mathrm{P})}$ and some $r$, then*

$$[\boldsymbol{A}_{(\mathrm{P})}\boldsymbol{\beta}^{(m)}]_r \longrightarrow +\infty$$

*along every likelihood-maximizing sequence $\{\boldsymbol{\beta}^{(m)}\}$.*

*Proof.* Fix $\boldsymbol{d} \in C_{(\mathrm{P})}$ and a row $r$ satisfying $[\boldsymbol{A}_{(\mathrm{P})}\boldsymbol{d}]_r > 0$. The blocks $\boldsymbol{X}_+$ and $-\boldsymbol{X}_+$ force all signed margins corresponding to positive counts to be zero. Hence, row $r$ belongs to the block $-\boldsymbol{X}_0$ and corresponds to an observation $i$ with $y_i = 0$. Thus,

$$[\boldsymbol{A}_{(\mathrm{P})}\boldsymbol{\beta}]_r = -\boldsymbol{x}_i^\top \boldsymbol{\beta}, \qquad \kappa_i = -\boldsymbol{x}_i^\top \boldsymbol{d} > 0\,.$$

Along $\boldsymbol{\beta} + t\boldsymbol{d}$, the corresponding log-likelihood contribution is $-h(\eta_i - t\kappa_i)$, which increases towards zero, while every other contribution is nondecreasing. As a result, for every $\boldsymbol{\beta} \in \Re^p$ and $t \geq 0$,

$$\ell_{(\mathrm{P})}^* - \ell_{(\mathrm{P})}(\boldsymbol{\beta}) \geq \ell_{(\mathrm{P})}(\boldsymbol{\beta} + t\boldsymbol{d}) - \ell_{(\mathrm{P})}(\boldsymbol{\beta}) \geq h(\eta_i) - h(\eta_i - t\kappa_i)\,.$$

Letting $t \to \infty$ and using Assumption 4 gives

$$0 < h(\eta_i) \leq \ell_{(\mathrm{P})}^* - \ell_{(\mathrm{P})}(\boldsymbol{\beta})\,.$$

Along any likelihood-maximizing sequence $\{\boldsymbol{\beta}^{(m)}\}$, the right-hand side tends to zero. Hence, $h(\eta_i^{(m)}) \to 0$, where $\eta_i^{(m)} = \boldsymbol{x}_i^\top \boldsymbol{\beta}^{(m)} + o_i$. Assumption 4 then implies $\eta_i^{(m)} \to -\infty$. Since $o_i$ is fixed and finite,

$$[\boldsymbol{A}_{(\mathrm{P})}\boldsymbol{\beta}^{(m)}]_r = -\boldsymbol{x}_i^\top \boldsymbol{\beta}^{(m)} = o_i - \eta_i^{(m)} \longrightarrow +\infty\,,$$

establishing the result. $\square$



\end{document}